\documentclass[pdflatex,sn-apa]{sn-jnl}%

\usepackage{graphicx}%
\usepackage{multirow}%
\usepackage{amsmath,amssymb,amsfonts}%
\usepackage{amsthm}%
\usepackage{mathrsfs}%
\usepackage[title]{appendix}%
\usepackage{xcolor}%
\usepackage{textcomp}%
\usepackage{manyfoot}%
\usepackage{booktabs}%
\usepackage{algorithmicx}%
\usepackage{algpseudocode}%
\usepackage{listings}%
\usepackage{amsmath}%
\usepackage[section]{placeins}

\theoremstyle{thmstyleone}%

\theoremstyle{thmstyletwo}%

\theoremstyle{thmstylethree}%

\begin{document}

\title[Swift Tsunami Arrival Time Estimation (STATE)]{Swift Tsunami Arrival Time Estimation (STATE)}

\author[1]{\fnm{Ashley} \sur{Spencer}}\email{ashspenc@student.byu.edu}

\author[2]{\fnm{Hayden J.} \sur{Ringer}}\email{hringer@vt.edu}

\author*[1]{\fnm{Jared P.} \sur{Whitehead}}\email{whitehead@mathematics.byu.edu}

\affil*[1]{\orgdiv{Mathematics Department}, \orgname{Brigham Young University}, \orgaddress{\street{A-209 ASB}, \city{Provo}, \postcode{84602}, \state{Utah}, \country{United States}}}

\affil[2]{\orgdiv{Mathematics Department}, \orgname{Virginia Polytechnic Institute and State University}, \orgaddress{\street{925 Prices Fork Rd}, \city{Blacksburg}, \postcode{24060}, \state{Virginia}, \country{United States}}}

\abstract{We propose an algorithm that calculates the arrival time of a tsunami wave given minimal information about the source of that tsunami, i.e. only the longitude-latitude and origination time are required.  Built off Dijkstra's algorithm, our approach is remarkably efficient, typically requiring less than one second runtime on a conventional laptop.  We construct a graph on the gridded bathymetry with edges weighted by the travel time of a shallow water wave.  The starting point is shifted when the fault geometry of an earthquake is known.  The travel time is integrated along a B\'ezier curve that smooths the selected path.  After describing the implementation of the algorithm, we demonstrate its relative accuracy against more sophisticated (and computationally costly) approaches as well as comparing the accuracy against actual recent tsunami measurements.  We use GeoClaw simulations of the full shallow water equations in the Banda Sea, and observed arrival times from the 2006 Java and 2025 Kamchatka tsunamis.  The algorithm does not predict wave heights, but can complement existing early warning systems with an immediate first estimate.}%


\maketitle

\section{Introduction}
In the current paper, we introduce STATE: Swift Tsunami Arrival Time Estimation, an algorithm that rapidly estimates the arrival time of the first wave of a tsunami with no more information than the coordinates of the source (or even last observed location of the wave), the coordinates of the desired observation location, and a reasonably accurate bathymetry file for the region of interest.  As additional information is obtained such as the geometry of an earthquake rupture, STATE will update the estimated arrival time for the wave.  Key to STATE's flexibility is its ability to provide a predicted arrival time for any type of tsunami source, the only requirement is the current location of the wave and the desired observation location.

Since the 2004 Sumatra earthquake and subsequent Indian Ocean tsunami, the scientific community has banded together and invested substantial resources into providing a sound scientific basis for modeling tsunami propagation.  In the past $20+$ years, various numerical methods have been advanced which produce realistic simulations of the impact of tsunamis (see \citealp{berger2011geoclaw,wang2011comcot,baba2015parallel,xiao2015tsunami} for a few examples).  At the same time, the rapid growth of computational architectures has enabled detailed simulations of disaster prone regions, prompting investigations of potential tsunami hazards along coastlines throughout the world.  Further studies have used these highly tuned and accurate codebases to investigate the impact of past events, both those in the recent past \citep{arcos2015validating,reid2023tsunami,suzuki2023mechanism}, recent seismic history \citep{GrNgCuCi2018,PranantyoCummins2020,Cummins2020,harris2024discovery,krometis2025embracing}, and even earth's ancient past \citep{arbic2024tsunami}.

As remarkable as these achievements have been, these models can not be used directly for a rapid response, early warning system which is desperately needed for at-risk communities.  Early warning systems need to be able to reach the at-risk population within minutes of the initiation of an event, and every minute of delay is critical.  Even though the global seismometer network is sufficient to pinpoint an earthquake shortly after the rupture starts, it takes several minutes to explicitly provide all of the orientation, and accurate estimates of magnitude for seismic events, particularly those in the open ocean where the threat of tsunami generation is the greatest. This is an even greater issue for tsunamis that are not directly caused by seismic events.  Submarine landslides whose generation can come from earthquakes, or various other non-seismic sources generate devastating tsunamis and are harder to predict, and particularly more difficult to detect in real time (see \citealp{carvajal2019nearly,nakata2020submarine} for example).  Volcanic explosions can also generate tsunamis, either directly from the shock of the explosion itself \citep{carvajal2022worldwide} or from secondary sources such as a landslide as a result of the eruption \citep{muhari2019december,grilli2019modelling}. Accurate simulations of tsunami propagation and inundation require accurate representation of the initial state, which depends on accurate and reliable information on the source, something that is typically not available for several minutes at best, and most probably for several days particularly for volcanic activity.  Even if the initial state of the generated tsunami is known, the accurate simulation of the wave typically requires several hours of computational power, and even though parallelization and modern computational architectures have made this a feasible alternative, the initialization and subsequent simulation times are completely unacceptable for early warning systems.

One solution to this issue is to generate a library of pre-computed simulations.  Once a sufficient number of seismic readings are identified to provide a semblance of understanding for the source, the ``nearest'' simulation is used as a prediction for the early warning system \citep{lauterjung2010challenge,harig2020tsunami}. One issue with this approach is that even with a large suite of potential earthquake sources simulated, there is still a large number of missing scenarios, including tsunamis generated from landslides, and/or volcanic sources.  In some cases, there is no warning system for these types of events, and in the case of landslide-induced tsunamis, the warnings are often drastically incorrect in terms of wave heights and/or the arrival time of the wave \citep{muhari2019december,grilli2019modelling,nakata2020submarine}.  These issues can be partially addressed by relying on tsunami buoys strategically placed near potential sources and/or coastlines at risk which are then combined with computational models that are fine-tuned to the specific region.  Combining these efforts with existing earthquake early warning systems appears fruitful, but is highly region dependent and requires a substantial amount of computational resources available instantaneously in addition to reliable buoys placed at strategically relevant positions \citep{lin2015development,henneking2025real}.  Most recently, advances in undersea cable sensing technology \citep{mulia2020developments,aoi2023development} allow for real time detection of tsunamis, which is coupled with high-resolution simulations to predict both the arrival time and impact of incoming waves near critical coastlines \citep{henneking2025real}. An issue with these approaches for developing countries, such as Indonesia, is the placement and maintenance of buoys (something that historically has not worked well; \citealp{Guardian_2016}), and instantaneous access to significant computational resources.

Another approach related to the current investigation is ray tracing for tsunami waves \citep{sandanbata2018ray} which requires solution of the eikonal equation for non-dispersive (and adjustments for the dispersive case, see \citealp{glimsdal2013dispersion,sandanbata2018ray,latifah2024effect} for example) tsunami waves.  The solution of the eikonal equation produces a path (ray) over which the tsunami is anticipated to travel from a point source to various locations of interest. Concentration of these rays indicates amplification of the tsunami wave amplitude, whereas a dilution of the rays implies a lessening of the wave amplitude.  The time of travel is also a natural by-product of the solution of the eikonal equation, and can be used for early warning measures at a fraction of the cost of the full hydrodynamic simulations \citep{woods1987effect,satake1988effects,gusman2017fault,linthon2019study,latifah2024effect}. A discretized ray-tracing approach which relies on the shortest path algorithm (akin to our proposed algorithm below) is described in \cite{zhang2004method}.  Discretization of the ray-tracing method across discrete bathymetric readings is related to the development of STATE, a connection that will be explored in a later work.

The model developed here is similar to the tracing of surface gravity waves in \cite{kadri2024great}.  A key component of the early warning system developed in \cite{kadri2024great} is to use Dijkstra's algorithm coupled with the phase speed of surface gravity waves, to predict the path and arrival of tsunamis.  STATE is distinct from their approach in that we assume a shallow water wave accurately represents the tsunami with a correspondingly simplified wave speed, and we incorporate additional adjustments to Dijkstra's algorithm to smooth out the tsunami path and account for the geometry of the earthquake itself.  We also provide a thorough set of computational comparisons to artificially generated and simulated tsunamis to verify the accuracy of STATE relative to the more expensive simulations using GeoClaw.

STATE addresses some of the issues discussed above with regard to efficiency of early warning systems with limited data in an approach distinct from ray tracing, by providing a rapid calculation of tsunami arrival times while requiring only the observation of either the start of the wave, or a single measurement of the wave somewhere along its path.  This does not predict the wave heights at the arrival locations (see \citealp{kadri2024great} for some alternative approaches along these lines), and there is some loss in accuracy particularly for complicated coastlines and/or bathymetries. Even so, we will demonstrate that STATE is a viable alternative to existing methods and can be used in concert with existing early alert systems to augment more sophisticated physical models with a rapid response option.

\section{Data}
\begin{figure}[ht]
\begin{center}
\includegraphics[width=1\textwidth]{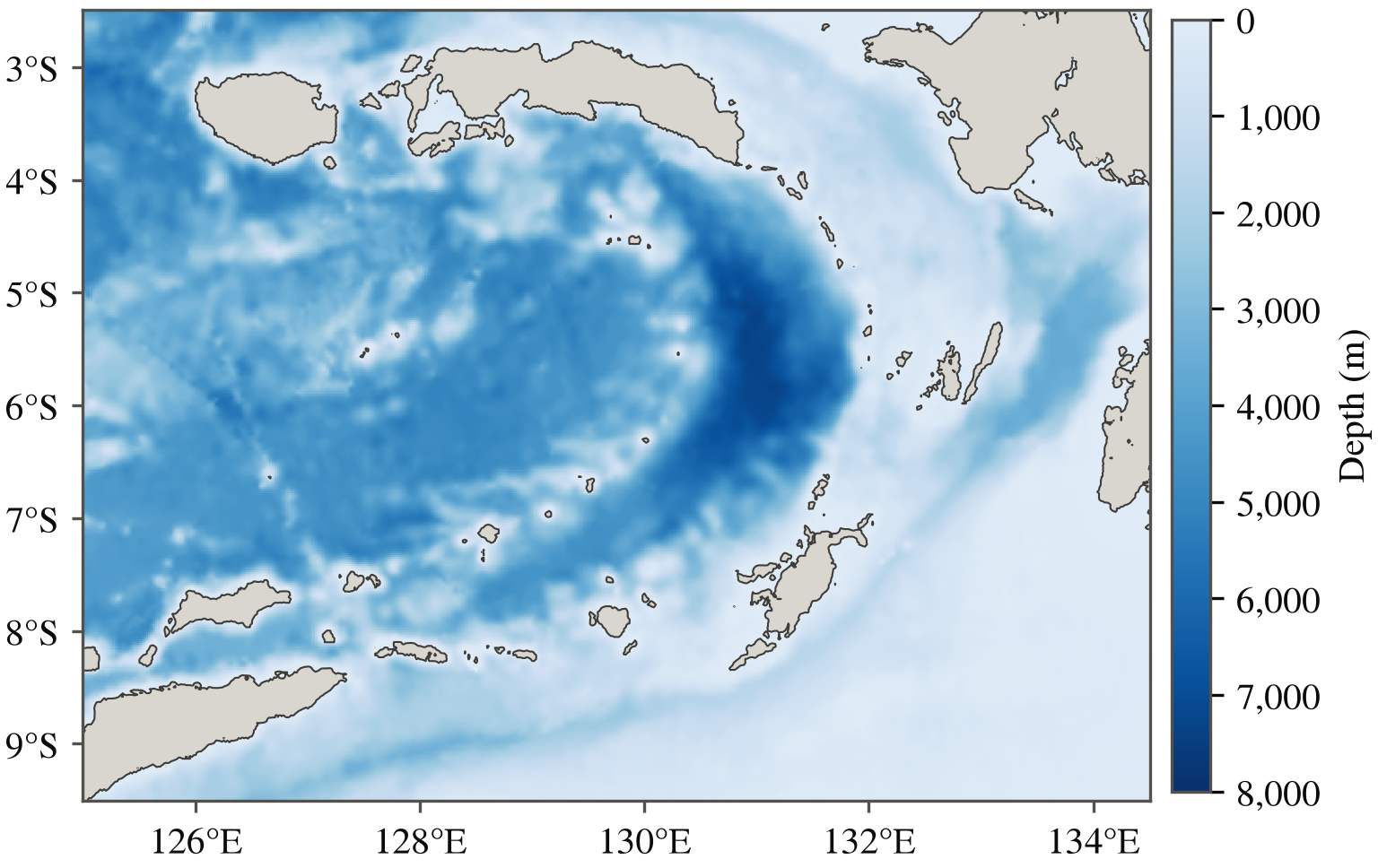}
\end{center}
\caption{An example of bathymetric data for the Banda Sea in Eastern Indonesia for data pulled from the global GEBCO database (freely accessible online).  This dataset is available at the default resolution of 15 arcseconds, offering a coarse approximation of the ocean floor. }\label{fig:bathydat}%
\end{figure}

The only data required for STATE is a reasonably accurate bathymetry file such as that depicted in Fig.~\ref{fig:bathydat} for the Banda Sea in eastern Indonesia (the more accurate the bathymetry the more accurate the approximate arrival time but also the more computational expense both for storage and computational time), the initial location of the wave generation (or equivalently the most recently observed location of the wave), and the desired observation locations.  For the examples demonstrated here,  we use the freely available GEBCO data \citep{GEBCO} for bathymetry. To validate STATE, we run comparisons both with simulated tsunamis via the GeoClaw model \citep{berger2011geoclaw}, and actual data from the Pangandaran 2006 earthquake and tsunami off the southern Java coast (see \citealp{lavigne2007java}), and some observations from the recent Kamchatka 2025 tsunami \citep{NCEI_tsunami_db}.  Comparisons with observed data are limited as arrival times for actual tsunamis are rarely recorded, and even when that data is recorded, it is most often for the maximal wave arrival time and not the first wave arrival time (which is the predicted value from STATE).

\section{Methods}
The primary tool used in the development of STATE is Dijkstra's algorithm \citep[see][]{dijkstra2022note}, although we also make use of B\'ezier curves to smooth the path derived from Dijkstra in addition to several other mathematical constructs to provide the initial location for Dijkstra's algorithm to initiate.

\subsection{Basic application of Dijkstra's algorithm}
Dijkstra's algorithm is a graph-based search method used to identify the shortest path between two nodes on a weighted graph. It is commonly applied in contexts such as minimizing travel time when selecting a route in a transportation network.  In this setting, each road in the transportation network is represented as an edge of the graph and travel times serve as the weights. Modifications of Dijkstra's algorithm are still used in modern route planning \citep{fan2010improvement,wang2011application} in a variety of settings.

For tsunami arrival time estimation, we begin by constructing a graph based on bathymetric data. For a given discrete bathymetric data set (see Fig.~\ref{fig:bathydat} for example) with data specified along a grid of $(x,y)$ values (typically $x$ is longitude and $y$ is latitude), we generate a graph whose nodes correspond to each grid point of the bathymetric data.  An edge is created between two nodes if the corresponding grid cells are neighboring in the bathymetry data set.  The weight of that edge is specified as the estimated time it takes for the wave to travel from the center of one grid cell to the next.  This can be well approximated by relying on the well known wave speed of shallow water waves, i.e.
\begin{equation}
    v = \sqrt{gd},
\label{eq:wavespeed}
\end{equation}
where $v$ is the tsunami velocity, $g$ is the gravitational acceleration, and $d$ is the water depth (measured bathymetric value).  Rearranging this relation, we see that the time it takes for a tsunami to travel a distance $l$ (and hence the edge weight between two nodes a distance $l$ apart) is given by:
\begin{equation}
\tau = \frac{l}{\sqrt{g \bar{d}}},
\label{wavetime}
\end{equation}
where $\tau$ is the travel time, $l$ is the distance traveled, and $\bar{d}$ is the average depth or bathymetric reading over the entire distance traveled.  With the time between nodes prescribed as the relative cost from one node to another, we have specified a  weighted graph.

The simplest application of Dijkstra's algorithm will require only the input of the longitude-latitude location of the source $(x_0,y_0)$ and the longitude-latitude coordinates of the desired observation location $(x_1,y_1)$.  The two grid cells $X_0$ and $X_1$ that are nearest these two coordinates identify the two nodes on the graph.  Dijkstra's algorithm is then used to identify the path over which the tsunami will travel fastest in order to reach the observation grid cell $X_1$, starting from $X_0$.  The total time for the wave arrival is estimated as $T = \sum_i \tau_i$ where the summation is taken over all of the edges connecting $X_0$ and $X_1$ as identified by Dijkstra's algorithm, i.e. all edges along the shortest path.

\subsection{Adjustment for seismic sources with known fault parameters}
\label{subsec:shift}
\begin{figure}[ht]
\begin{center}
\includegraphics[width=0.8\textwidth]{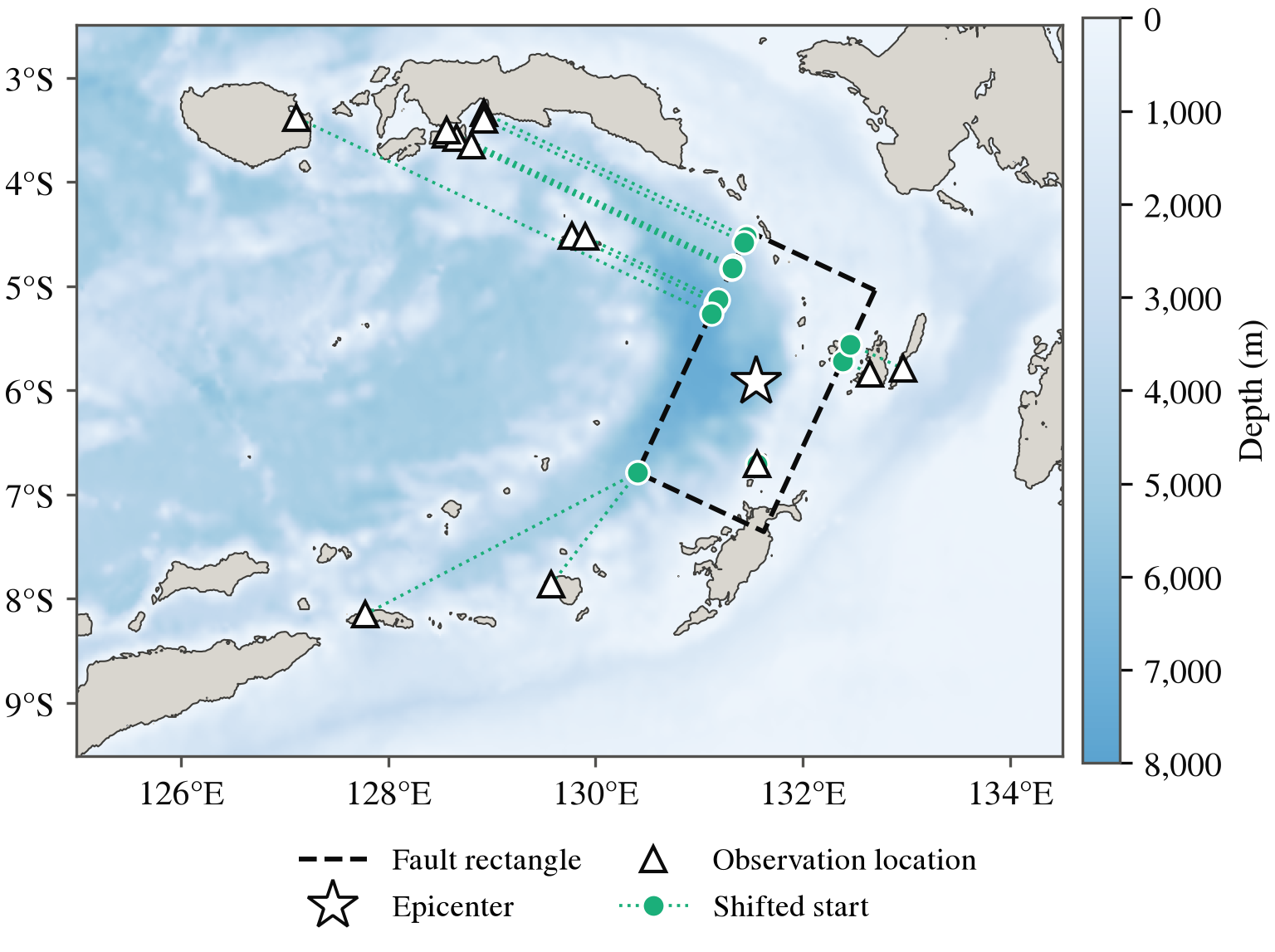}
\end{center}
\caption{The figure illustrates the earthquake epicenter and the rectangular fault area representing the portion of the seafloor that slips during the event. The green points along the fault boundary mark the algorithm's shifted starting positions, corresponding to the physically plausible locations from which tsunami waves may initiate.  Note that the tsunami origination location may be different for different observation locations as indicated.}\label{fig:rupt_area}
\end{figure}

The algorithm introduced above is ideal for point sources, or for instances when a wave is observed dynamically e.g. at a buoy in the open ocean.  For seismic sources where seismometers have provided initial estimates on the source, this approach is overly simplistic, as rupture zones are most certainly not points in space, but regions in physical space over which the wave is generated.  If an initial fault plane solution is proposed for a rupture, then the corresponding region of seafloor uplift is first identified.  The next step outlines the boundary of the fault plane in longitude-latitude space and then initiates Dijkstra's algorithm at the point on the rupture that is geographically closest to the observation location, as illustrated in Fig.~\ref{fig:rupt_area}. A simpler (and computationally cheaper) approach is to move the initial wave starting point half the width of the rupture from the hypocenter toward the observation point.  The latter only requires width and not length or strike, but we believe the former is more physically motivating, so we implement that method for the comparisons below.  In circumstances where the width of the rupture is available, but detailed information regarding the fault plane is not, we can resort to the simpler approach requiring width only.

\subsection{B\'ezier Curves for smoothing the tsunami path}
\label{subsec:bezier}
\begin{figure}[ht]
\begin{center}
\includegraphics[width=0.8\textwidth]{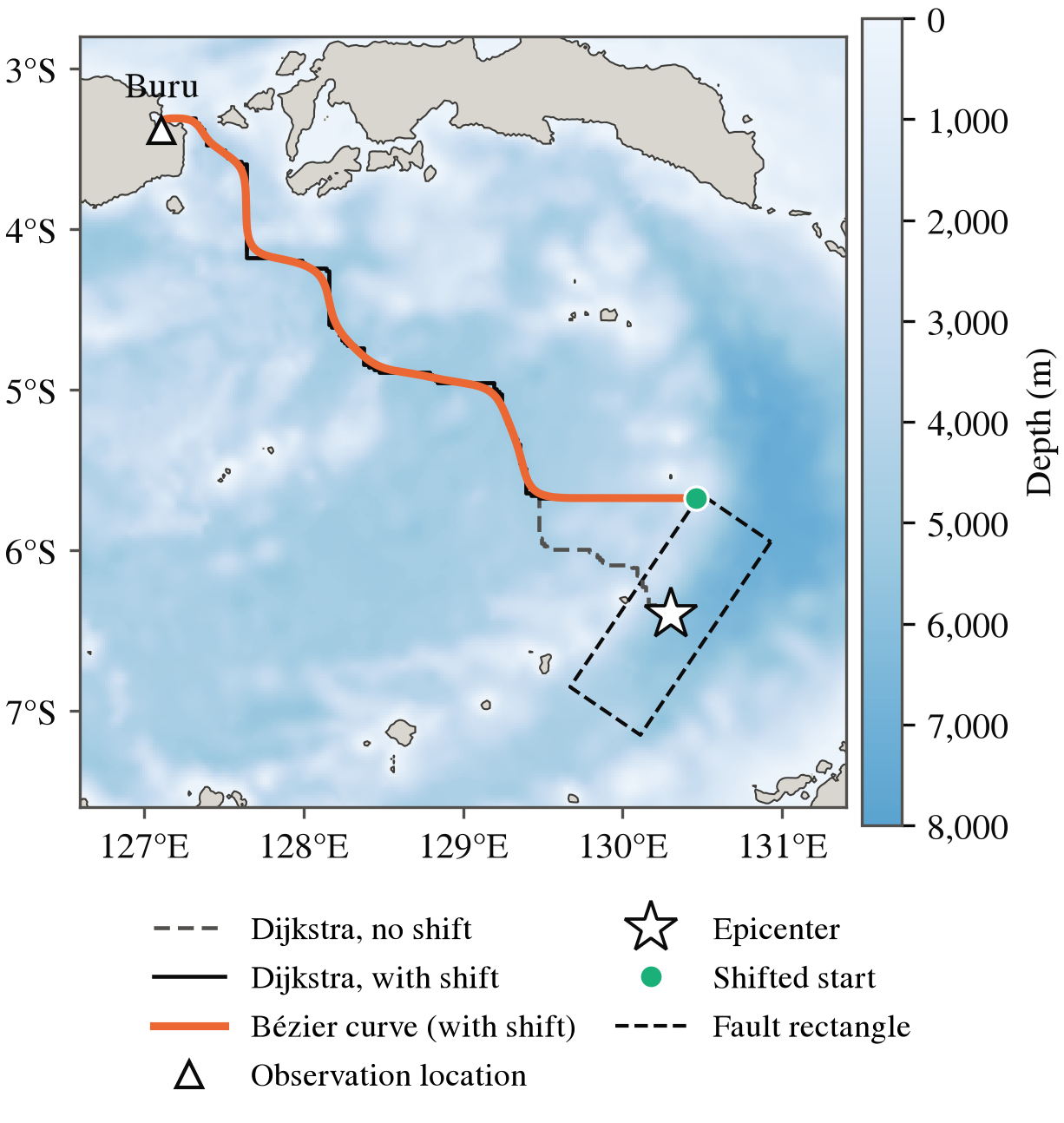}
\end{center}
\caption{The wave-propagation path from the earthquake origination point to Buru. The Dijkstra path contains abrupt right-angle turns imposed by the grid structure, while the B\'ezier curve smooths these transitions to produce a more physically realistic path.}\label{fig:paths}
\end{figure}

A significant concern with using Dijkstra's algorithm on a discrete bathymetric grid is that the optimally selected path will consist entirely of perpendicular changes in direction, i.e. the expected path of the wave will be irregular. These abrupt (non-differentiable) wave paths are not physical but will be common particularly for coarse bathymetric data.  More importantly for our purposes, perpendicular changes in the wave path produce unrealistic arrival times by extending the total distance the wave travels. To obtain a smooth and physically meaningful propagation curve for STATE, we employ B\'ezier curves as described here (see Fig.~\ref{fig:paths}).%

A B\'ezier curve \citep{farin2014curves} provides a smooth parametric representation of a path and is defined by a set of control points \(\mathbf{P}_0, \mathbf{P}_1, \ldots, \mathbf{P}_n\)  (we use the path nodes from Dijkstra's algorithm as control points in our setting):
\begin{equation}
\mathbf{B}(t) = \bigl(x(t), y(t)\bigr) = \sum_{i=0}^{n} \binom{n}{i} (1-t)^{\,n-i} t^i \, \mathbf{P}_i,
\quad t \in [0,1],
\label{eq:bezier}
\end{equation}
where \(\mathbf{P}_i = (x_i, y_i)\) and \(\binom{n}{i}\) denotes the binomial coefficient.  The tangent vector along the curve is given by the derivative:
\begin{equation}
\frac{d\mathbf{B}}{dt} = \left( \frac{dx}{dt}, \frac{dy}{dt} \right)
= n \sum_{i=0}^{n-1} \binom{n-1}{i} (1-t)^{\,n-1-i} t^i \, (\mathbf{P}_{i+1} - \mathbf{P}_i),
\label{eq:bezier_der}
\end{equation}
and its magnitude, with $x$ and $y$ converted from degrees of longitude and latitude to meters, defines the differential arc length:
\begin{equation}
ds = \sqrt{\left(\frac{dx}{dt}\right)^2 + \left(\frac{dy}{dt}\right)^2} \, dt.
\label{eq:ds}
\end{equation}
B\'ezier curves are widely used to approximate smooth paths in engineering and physics due to their computational simplicity and flexibility in controlling curvature via the control points.  These curves attached to the Dijkstra control nodes provide a smooth representation of the wave's path and the arc length can be computed by integrating Eq.~\eqref{eq:ds} along the entire curve.

\subsection{Simpson's Rule}\label{sec:method_simpsons}
The B\'ezier curve provides a geometrically realistic propagation path, but it does not itself encode wave travel time. To compute tsunami arrival times for STATE, the travel time $T$ along the path is calculated as the line integral:
\begin{equation}
T = \int_0^1 \frac{ds}{v}
  \label{eq:time}
\end{equation}
which, using the expressions for differential arc length Eq.~\eqref{eq:ds} and shallow-water wave speed Eq.~\eqref{eq:wavespeed}, takes the form:
\begin{equation}
T = \int_0^1 \frac{\sqrt{\left(\frac{dx}{dt}\right)^2 + \left(\frac{dy}{dt}\right)^2}}{\sqrt{g \, d(x(t), y(t))}} \, dt.
  \label{eq:more_time}
\end{equation}
Because the B\'ezier curve does not generally pass through the nodes of the bathymetry grid, the depth \(d(x(t), y(t))\) must be evaluated at arbitrary off-grid points. We obtain these values using a two-dimensional interpolation of the gridded bathymetry.
 The integral in Eq.~\eqref{eq:time} cannot be evaluated analytically, so we approximate it numerically using Simpson's rule (a numerical integration technique) as described below, where the integrand
follows directly from Eq.~\eqref{eq:more_time}.

Simpson's rule is a numerical method for approximating the integral of a function over an interval $[a,b]$. The interval is divided into $N$ sub-intervals (with $N$ even), and the integral is approximated by a weighted sum of function evaluations at evenly spaced points:
\begin{equation}
\int_a^b f(x) \, dx \approx \frac{b-a}{3N} \Biggl[ f(x_0) + 4 \sum_{\substack{j=1 \\ j \text{ odd}}}^{N-1} f(x_j)
+ 2 \sum_{\substack{j=2 \\ j \text{ even}}}^{N-2} f(x_j) + f(x_N) \Biggr],
\label{eq:simpsons}
\end{equation}
where \(x_j = a + j \frac{b-a}{N}\) and \(f(x_j)\) is the function evaluated at each subinterval.
This method is particularly effective when the integrand is smooth, as it approximates the function locally with quadratic polynomials.

\begin{figure}[ht]
\begin{center}
\includegraphics[width=0.8\textwidth]{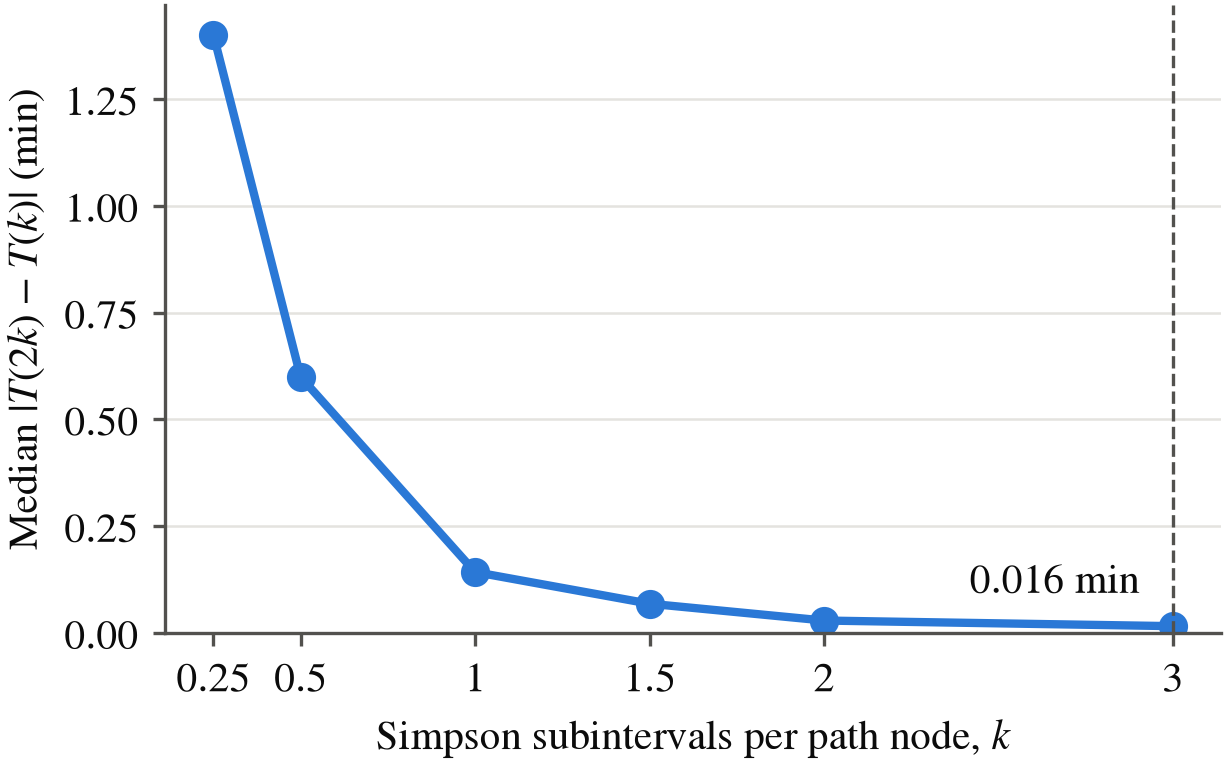}
\end{center}
\caption{Median change in predicted arrival time between $k$ and $2k$ subintervals per node}\label{fig:simpsons}
\end{figure}

Figure~\ref{fig:simpsons} illustrates the median change in the predicted arrival time when doubling the subintervals per node. This was carried out at 33 observation locations, some in the Banda Arc, and others in the Pacific Ocean in order to test paths with widely varying lengths. There is only a $0.016$ minute change when moving from 3 to 6 subintervals per node. Thus, we adopt the rule of 3 subintervals per path node for all future calculations.

\subsection{Quantitative comparisons}
We compare STATE with GeoClaw, a finite-volume based numerical package that solves the full nonlinear shallow water equations using a dynamically adaptive mesh to follow the tsunami wave's evolution \citep{berger2011geoclaw}. For the GeoClaw simulations, we use the same 15-arcsecond bathymetry file as that used in STATE, as depicted in Fig.~\ref{fig:bathydat}.  The model resolution is dynamically adaptive to follow the wave, ranging from 6 arcminute to 3 arcsecond resolution.  All other settings in GeoClaw are left as defaults; the time-step is adjusted to achieve a desired Courant--Friedrichs--Lewy number of 0.75 and a second-order scheme with the MC-limiter is used in all simulations.

To evaluate the accuracy of STATE for wave arrival time, we ran 799 GeoClaw simulations, each recording the wave arrival time at 14 distinct locations in the Banda Sea.  For these simulations, the earthquake parameters were randomly drawn from the prior distribution described in \cite{ringer2021methodological} which gives a probabilistic representation of the Banda Arc, a megathrust subduction zone in eastern Indonesia.  Some of the generated tsunamis from this random draw were not physical (earthquakes with width exceeding the length etc.) so such simulations were discarded leaving 515 simulated earthquakes across 14 locations for a total of 7,210 earthquake-location pairs. However, for some observation locations, the GeoClaw simulation didn't finish or returned a meaningless value, so those instances were dropped. There were 6,810 earthquake-location pairs, or approximately 500 tsunamis per location. To compare these simulations with STATE, we treated the wave arrival time from the GeoClaw simulations as a ground truth variable, and computed the signed error (in minutes) between the arrival time given by STATE and that computed using GeoClaw.

Similar comparisons are made with actual observations for recent tsunamis on the southern coast of Java, and the 2025 Kamchatka earthquake and tsunami in the Pacific Ocean.  These comparisons to actual data are less robust due to the lack of recorded wave arrival times for most actual tsunamis.

\section{Results}
To validate the accuracy and gauge the actual computational cost of STATE, we focus on the Banda Sea whose bathymetry is depicted in Fig.~\ref{fig:bathydat}.  The algorithm runs in approximately one second on an entry-level laptop. As a representative example, consider an earthquake with an epicenter at coordinates (6.4$^\circ$S, 130.3$^\circ$E) and an observation point on the island of Buru, located at
(3.4$^\circ$S, 127.1$^\circ$E).
The algorithm identifies the shortest-time path between these two locations, consisting of distinct grid points in the bathymetric file, and computes an estimated tsunami arrival time of approximately $70.86$ minutes.

Incorporating the adjustment for seismic sources described in Section~\ref{subsec:shift}, using a rupture width of $58{,}800$ meters, a length of $160{,}800$ meters, and a strike of $214.2 ^\circ $, the estimated arrival time for the Buru scenario is $66.23$ minutes.

Implementing the B\'ezier and Simpson techniques described in Section~\ref{subsec:bezier} and Section~\ref{sec:method_simpsons}, the model predicts an arrival time of
$56.27$ minutes for Buru as seen in Fig.~\ref{fig:paths}, which is reasonably close to GeoClaw's ground-truth estimate of $52.79$ minutes. This example showcases the adjustments working well; however, that is not always the case. As discussed below, the seismic shift and Simpson's rule can (in some instances) overcorrect, producing a more extreme underestimate.

\FloatBarrier
\subsection{Comparison with GeoClaw simulations}

\begin{figure}[ht]
\begin{center}
\includegraphics[width=0.8\textwidth]{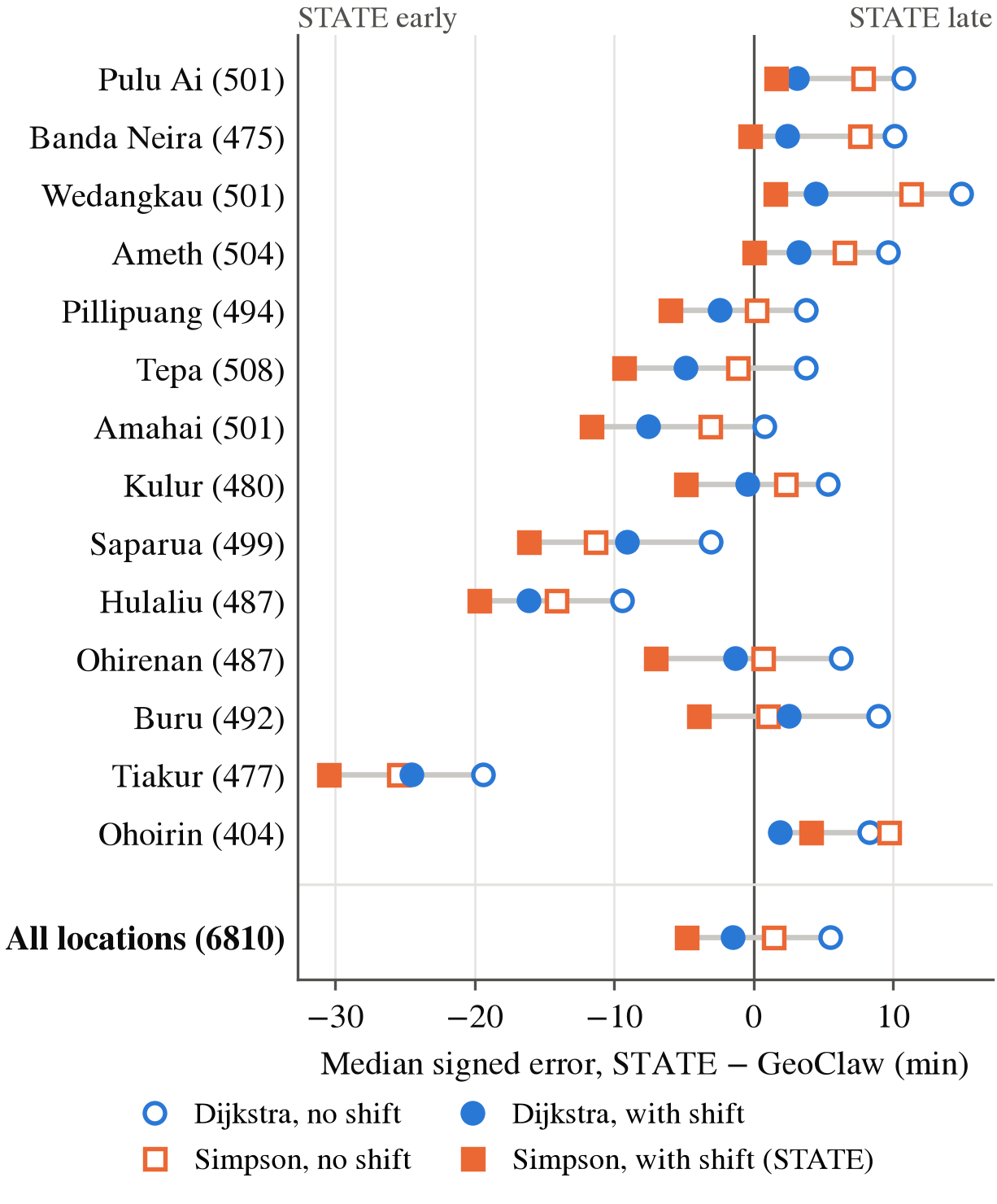}
\end{center}
\caption{Median signed error across all locations of interest. For each location the total number of observations is noted as well.}\label{fig:banda_method_medians}
\end{figure}

To examine the behavior of the different parts of STATE, Fig.~\ref{fig:banda_method_medians} shows the median signed error (STATE $-$ GeoClaw). Figure~\ref{fig:banda_method_medians} is a range dot plot showing the median error of 400--500 tests for each observation location. A negative error means that STATE underestimated the arrival time, and a positive error means STATE overestimated the arrival time. Note that because we are examining the median, it may not be sufficient to make conclusions about accuracy, just general behavior.

We see that for most observation locations, Dijkstra's method only gives an overestimate, as expected. For the four closest observation locations (Pulu Ai, Banda Neira, Wedangkau, and Ameth) the adjustments from STATE place the median error decently close to zero. For the other observations (excluding Ohoirin), we see STATE produces an underestimate. Estimates for Tiakur are notably extreme. This is likely because  Tiakur is between two islands in a bay which influences the nonlinear evolution of the wave significantly via reflections from the complicated shoreline (an aspect not captured by STATE). Figure~\ref{fig:banda_method_medians} shows that the adjustments made to Dijkstra's algorithm (seismically realistic starting point, and smoothing via B\'ezier curves) lead to underestimates of the arrival time.

\begin{figure}[ht]
\begin{center}
\includegraphics[width=0.8\textwidth]{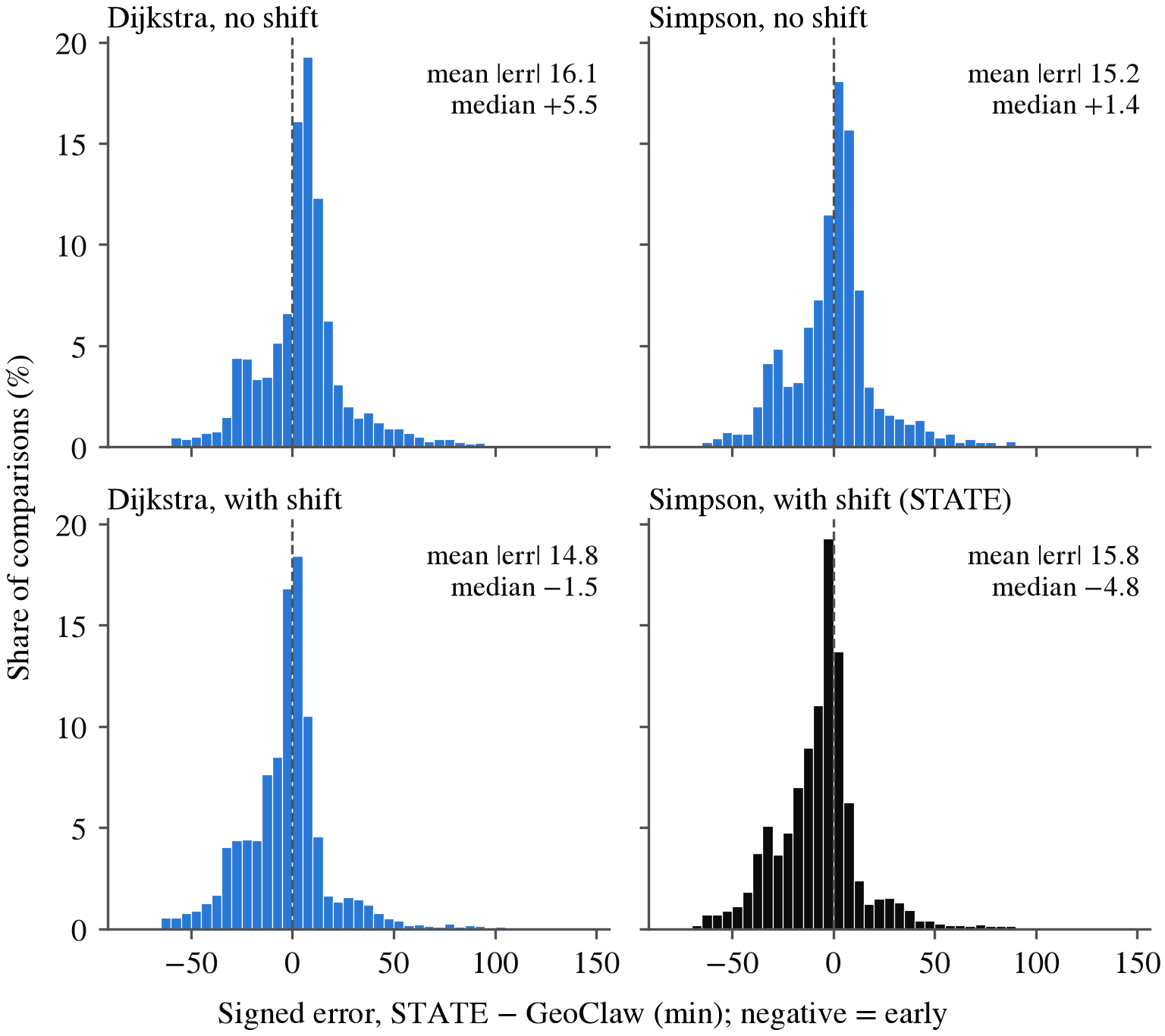}
\end{center}
\caption{Histograms of signed error (STATE $-$ GeoClaw) for each of the four methods proposed here from the simplest setting (upper left panel) to the most physically sophisticated (bottom right).  The histograms here are compiled from all observations across all of the tsunami simulations in the Banda Sea reported in this paper.}\label{fig:banda_methods}
\end{figure}

Figure~\ref{fig:banda_methods} further reinforces this. This figure shows a histogram of signed error for each method. We see for just Dijkstra's method the peak is positive and for STATE the peak is negative.

\begin{figure}[ht]
\begin{center}
\includegraphics[width=0.8\textwidth]{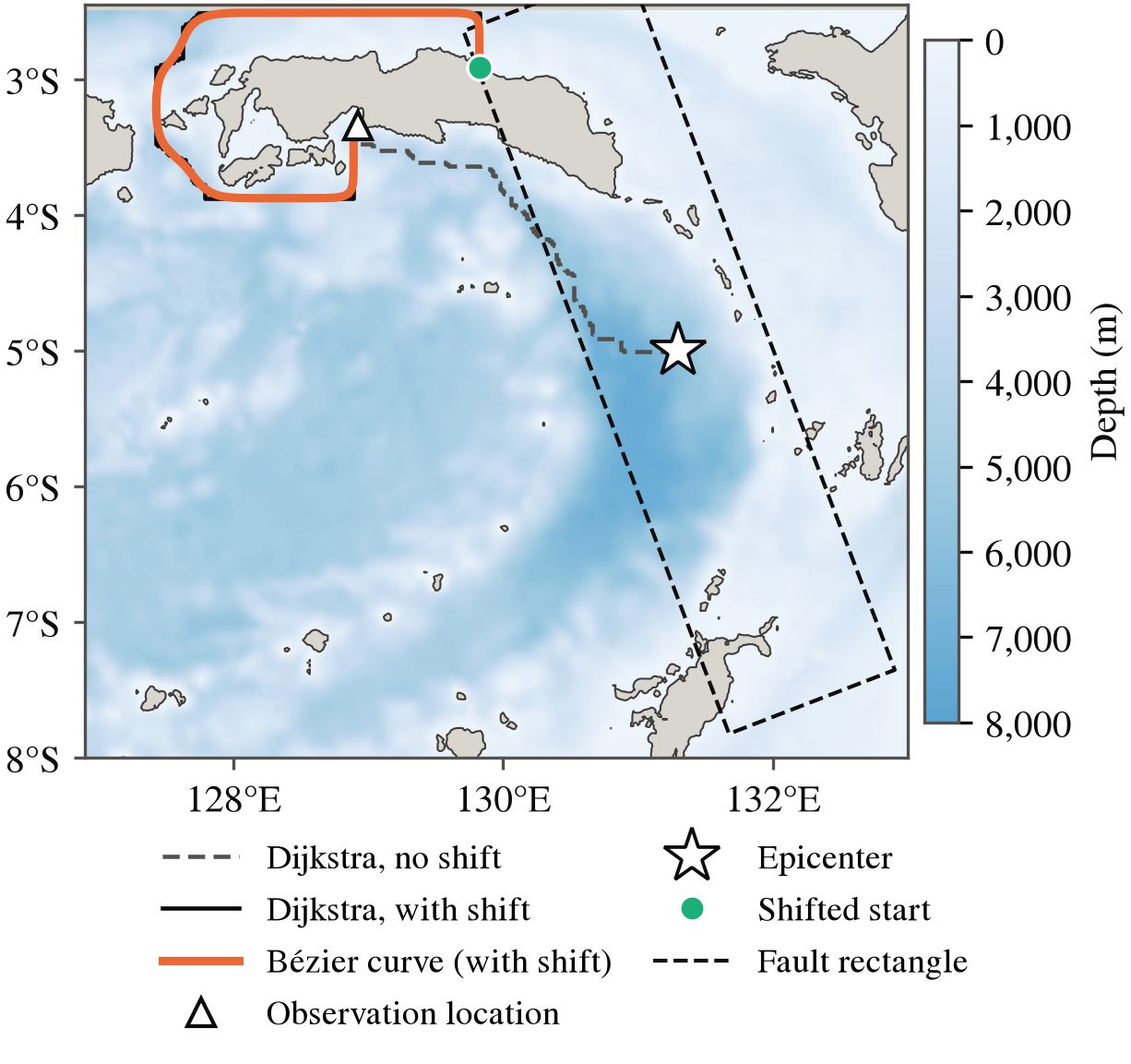}
\end{center}
\caption{An example tsunami where STATE selects a path around the north part of Seram, where the actual tsunami would have been initiated on the south of the island and hence reach the observation location much faster. The issue in this example is that STATE estimates the nearest point from the seismic source without regard to crossing water or land.}\label{fig:around_island}
\end{figure}

Shifting the starting point for the wave, as discussed in Section~\ref{subsec:shift}
 often helps with the overestimation from the original Dijkstra implementation, but as demonstrated in Fig.~\ref{fig:around_island} the shift can also cause issues.  In Fig.~\ref{fig:around_island} the earthquake was large enough so that the rupture zone extended well into the island of Seram. Hence, the tsunami wave will be mistakenly initialized on the north side of the island. In this scenario, STATE predicts 80.1 minutes, compared with 44.1 minutes from GeoClaw and 37.5 minutes from Dijkstra started at the epicenter.  This issue could be addressed by accounting for landmass obstacles when computing the point nearest the observation on the seismic source.

\begin{figure}[ht]
\begin{center}
\includegraphics[width=0.8\textwidth]{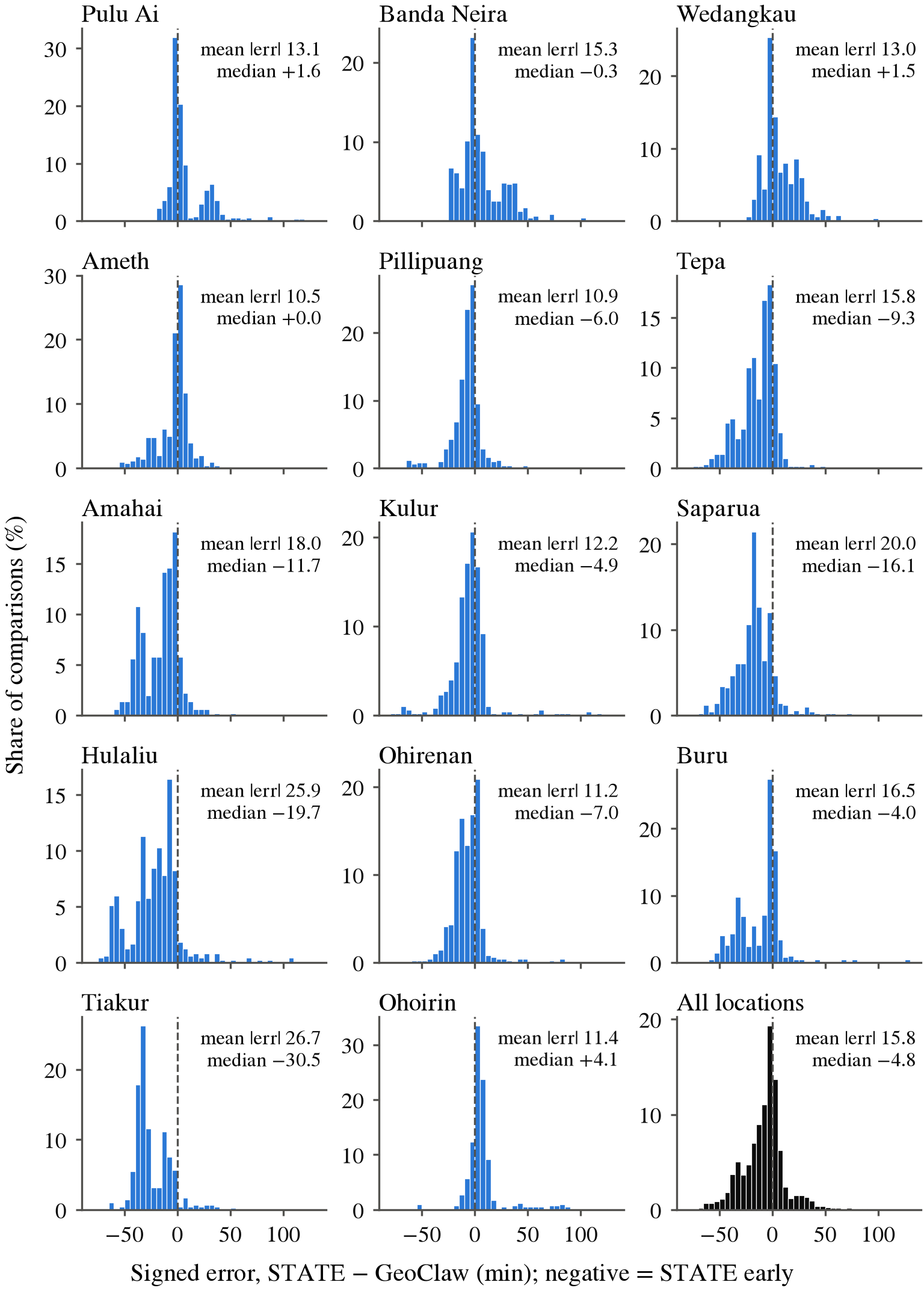}
\end{center}
\caption{Distribution of arrival differences over each observation location for the tests in the Banda Sea. Note that negative results indicate an underestimation on STATE's prediction, i.e. a faster arrival time than GeoClaw predicts.}\label{fig:err_hist}
\end{figure}

In order to quantify accuracy we examine the signed error of STATE for each observation location. Figure~\ref{fig:err_hist} shows this via histograms for each location.  Almost every observation location has mode near a zero offset indicating that the most likely scenario is little to no bias for most locations. Even so, Saparua, Hulaliu and Tiakur have particularly large errors. As mentioned above, this is likely due to the geography at these observation locations. Both Tiakur and Saparua are located in bays and Hulaliu is in a strait between two islands. STATE seems to predict more accurately for unobstructed observation locations such as Pulu Ai or Ameth. We see mean absolute errors ranging from 10.5--26.7 minutes with the overall mean absolute error being 15.8 minutes.

\FloatBarrier
\subsection{Kamchatka 2025}
Tsunami wave heights are regularly and typically accurately recorded for modern events, but the arrival time of the first wave following the seismic event is more rare.  There are various reasons for this, one being that the initial wave (which is predicted by STATE) is often not the most damaging and typically only the most damaging wave will be recorded.  Another reason is that in the case of significant tsunamis that cause loss of life and property, those in harm's way are often not focused on recording the time the wave arrives, whereas the height can be estimated after the event based on the extent of the damage, or water marks along trees or tall structures.  In addition, on the rare occasions where the tsunami arrival time is recorded, we anticipate that except for in rare circumstances, such measurements will be fraught with error due to the nature of the observation itself.

\begin{figure}[ht]
\begin{center}
\includegraphics[width=1.0\textwidth]{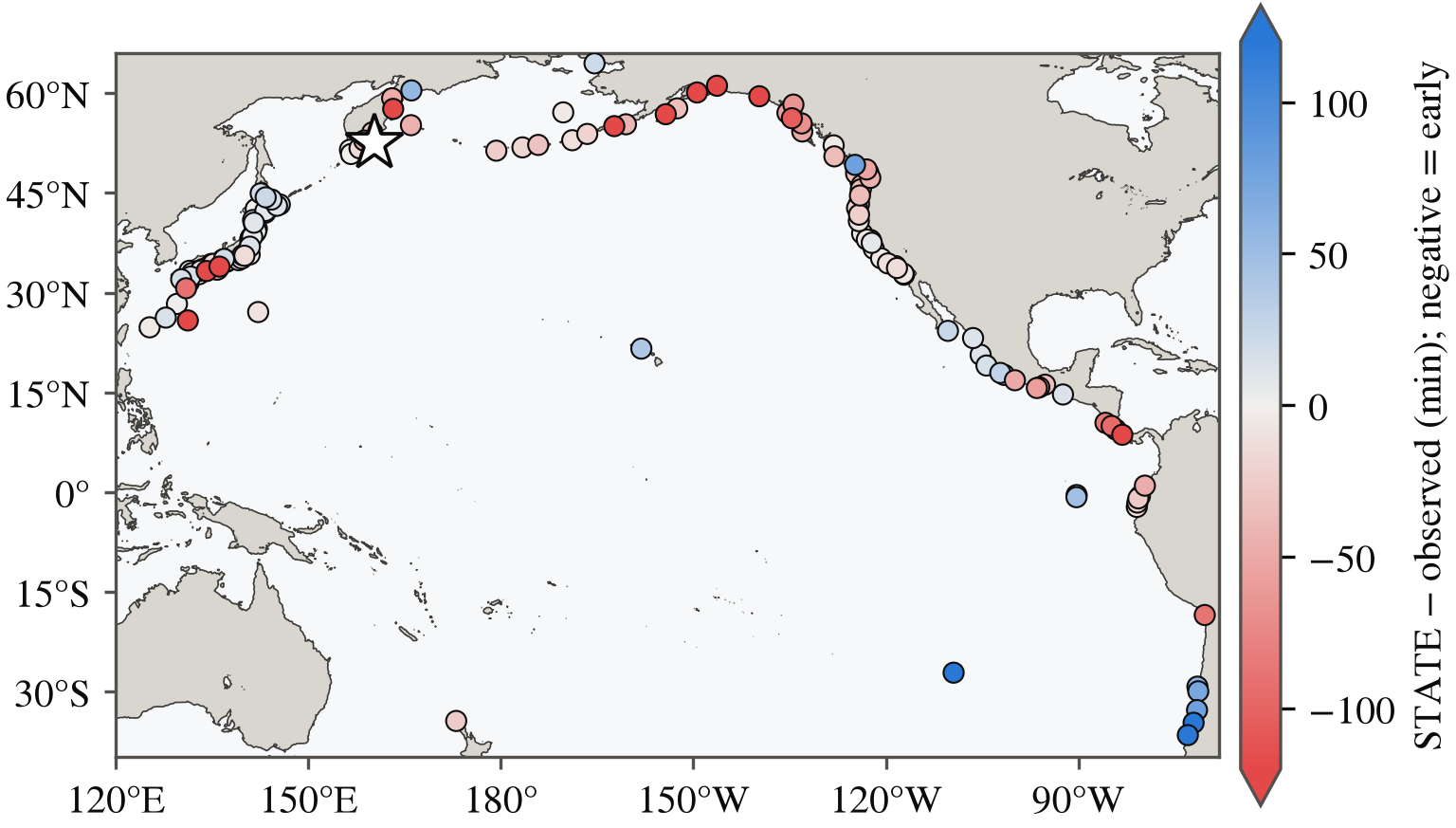}
\end{center}
\caption{Dot map of the observational locations impacted by the Kamchatka 2025 Earthquake with a diverging color scale.}\label{fig:pacific_map}
\end{figure}

\begin{figure}[ht]
\begin{center}
\includegraphics[width=1.0\textwidth]{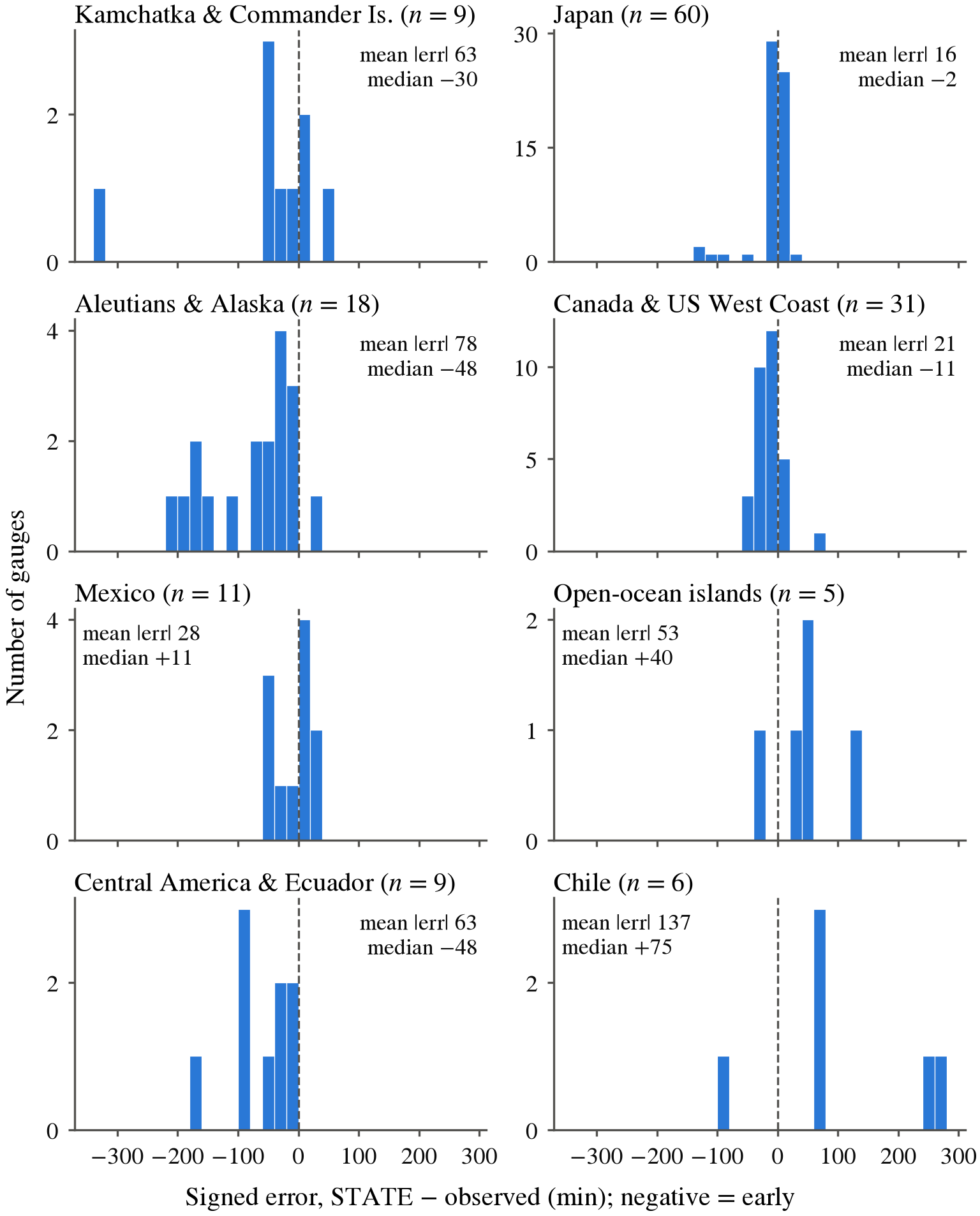}
\end{center}
\caption{Histograms of signed error (STATE $-$ observed) for regions impacted by the Kamchatka 2025 Earthquake. Also reported is the number of observations for each regional location.}\label{fig:pacific_regions}
\end{figure}

To make a comparison from an actual tsunami rather than a simulated one, we examine the 2025 Kamchatka Earthquake. We utilize source parameters from \citet{usgs2025kamchatka}, and observed first wave arrival times from the NCEI/WDS Global Historical Tsunami Database \citep{NCEI_tsunami_db}. There are 149 observation locations with recorded first wave arrival times ranging across the entire Pacific. Figure~\ref{fig:pacific_map} is a dot map that shows the spread of locations. Additionally, the color of the dot indicates the error, with a red dot being an underestimate from STATE and a blue dot being an overestimate from STATE (relative to the recorded value). Note that these locations are at a much farther distance, so our error can take on much larger values. We see that at gauges in Japan, STATE does decently well whereas farther locations like Chile have large overestimates. This is further showcased in Fig.~\ref{fig:pacific_regions}. These gauges were split by region. The locations in Japan close to the earthquake do reasonably well with a mean absolute error of 16 minutes, while Chile across the Pacific has a mean absolute error of 137 minutes.  As already noted, we are less concerned with underestimates from STATE for this data, as we anticipate that some of the observation information will actually be for waves that followed the initial one (which is what STATE predicts).

\begin{figure}[ht]
\begin{center}
\includegraphics[width=1.0\textwidth]{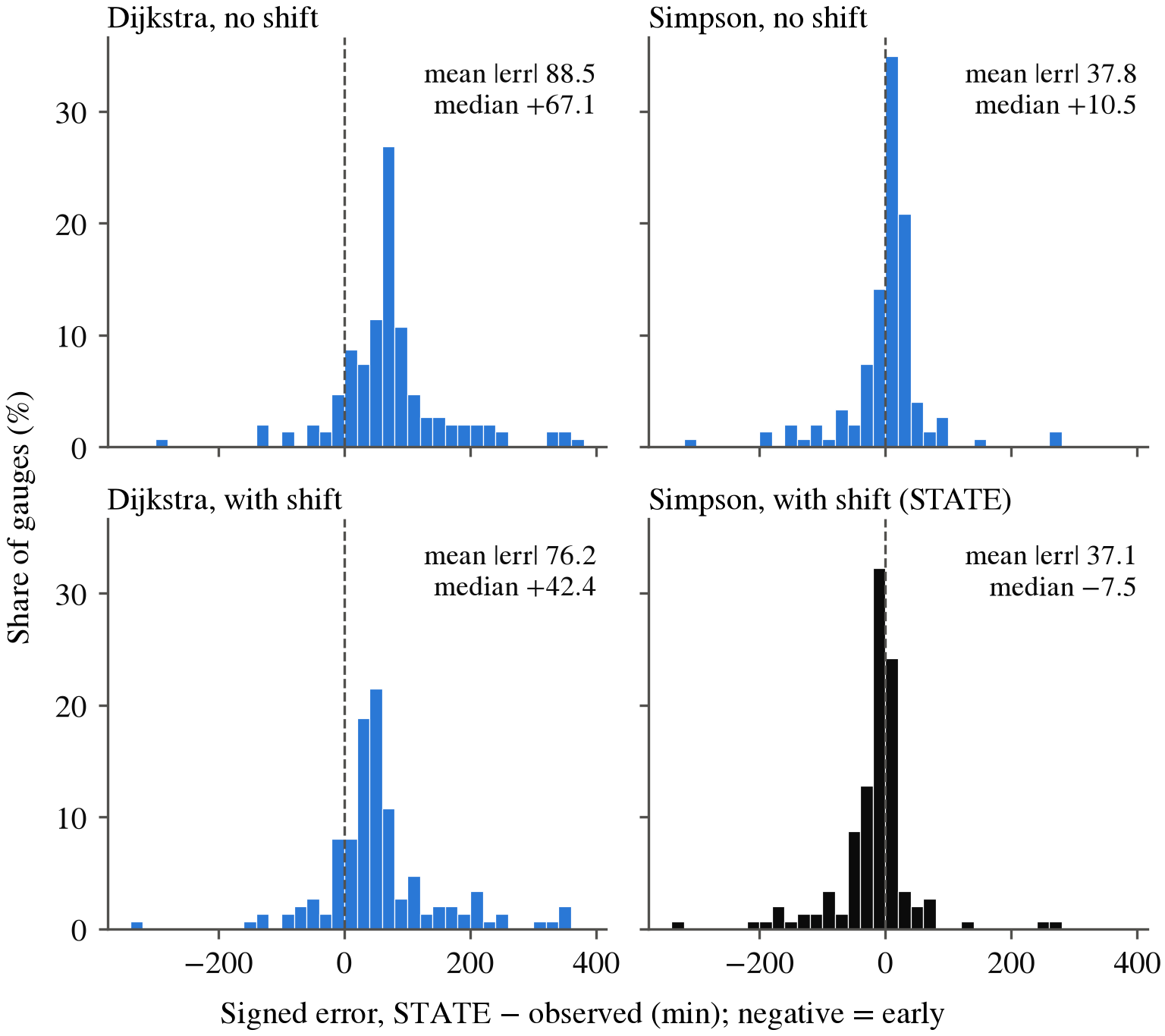}
\end{center}
\caption{Histograms showing the signed error for each method for the Kamchatka 2025 earthquake and subsequent tsunami.}\label{fig:pacific_methods}
\end{figure}

Figure~\ref{fig:pacific_methods} showcases the necessity of Simpson's rule for the Kamchatka 2025 data. With the longer paths the error from the discrete steps and rapid, perpendicular transitions has more time to compound, producing a larger overestimate in the Dijkstra method. STATE evens out this error by smoothing the path with a noticeable mode very near zero offset from the actual observed data.
\FloatBarrier

\subsection{Java 2006}
\begin{figure}[ht]
\begin{center}
\includegraphics[width=1.0\textwidth]{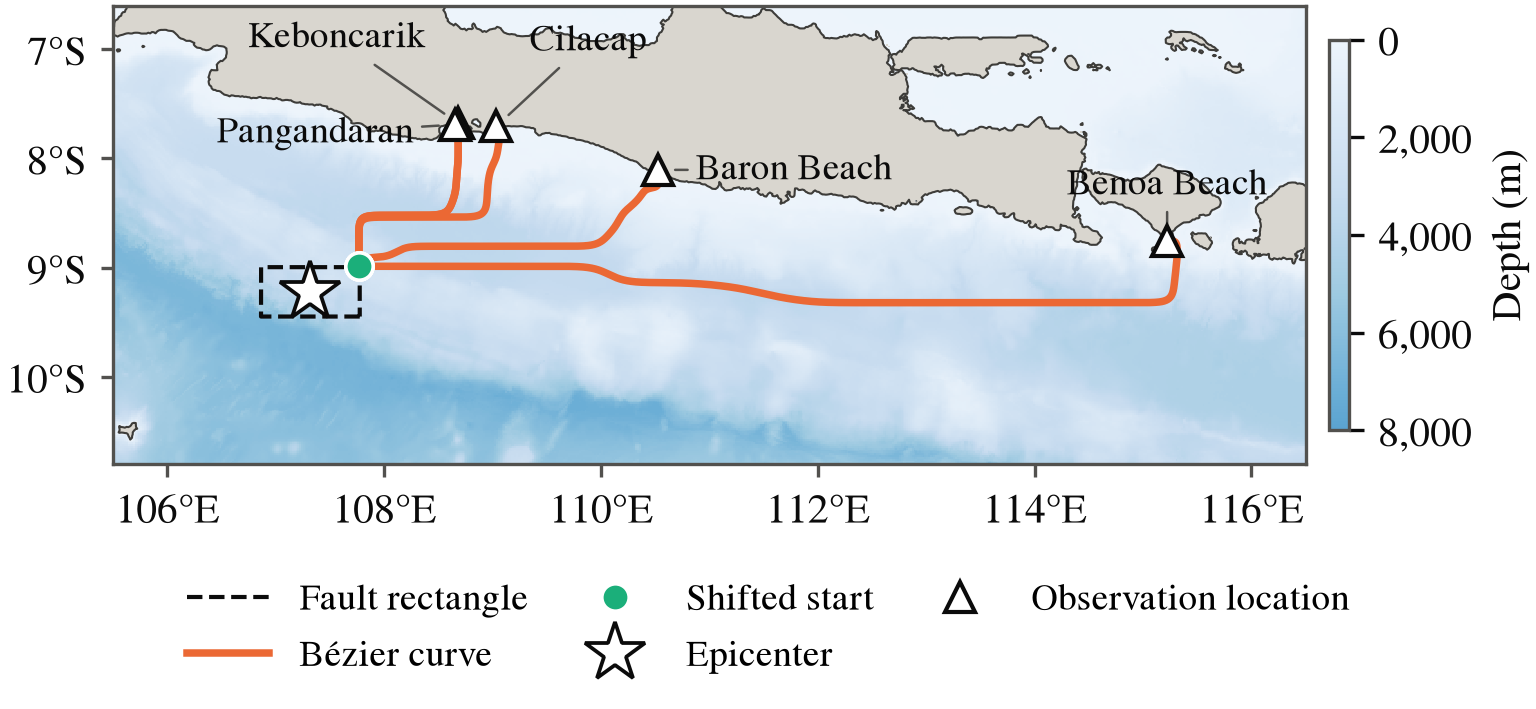}
\end{center}
\caption{The path selected by STATE for the first wave arrival for the 2006 southern Java earthquake.}\label{fig:java}
\end{figure}

Additionally, we tested recorded wave arrival times in \cite{lavigne2007java} for the 2006 southern Java tsunami that impacted much of the southern Java coast and was also observed in Bali.  Using the earthquake parameterization obtained from \cite{noaa2006java} and baseline GEBCO bathymetric data, we compare STATE estimations of wave arrival time with the recorded observations in \cite{lavigne2007java} which details the wave arrival time at 5 different locations.  The path of the initial wave to each observation location is depicted in Fig.~\ref{fig:java}.  The mean absolute error for each of these 5 observations was 9.6 minutes with predictions that were both over and underestimates. The predicted arrival times compared to the observed values are shown in Table~\ref{tab:error_runtime_by_location}.

\begin{table}[ht]
\centering
\caption{Observed first-arrival times of the 2006 South Java tsunami, STATE predictions,
signed error (STATE $-$ observed), and STATE runtime at each observation location.}
\label{tab:error_runtime_by_location}
\begin{tabular}{@{}l c c c c@{}}
\toprule
\textbf{Location} & \textbf{Observed (min)} & \textbf{STATE (min)} & \textbf{Signed error (min)} & \textbf{Runtime (s)} \\
\midrule
Baron Beach  & 70 & 47.3 & $-22.7$ & 0.11 \\
Cilacap      & 58 & 59.9 & $+1.9$ & 0.07 \\
Keboncarik   & 56 & 50.4 & $-5.6$ & 0.05 \\
Pangandaran  & 60 & 52.7 & $-7.3$ & 0.05 \\
Benoa Beach  & 100 & 110.6 & $+10.6$ & 0.15 \\
\midrule
\textbf{Mean} & & & $\mathbf{-4.6}$ & \textbf{0.09} \\
\textbf{Mean absolute} & & & \textbf{9.6} & \\
\botrule
\end{tabular}
\end{table}

\FloatBarrier
\subsection{Computational Cost}
The accuracy of STATE is not its selling point, but the simplicity of the model results in a computational speedup of several orders of magnitude. As shown in Table~\ref{tab:timing_comparison}, the average runtime for one simulation of all 14 observations in the Banda Arc is about half of a second (on an entry-level laptop), whereas the same test for GeoClaw will run for two and a half minutes on the supercomputer across 24 cores. In CPU time, the GeoClaw runtime is almost an hour. Thus, STATE achieves approximately a 250 time speedup for wall time and over 5,900 time speedup in CPU time. The average computational time for both STATE and GeoClaw as well as the relevant speedup factor are shown in Table~\ref{tab:timing_comparison}.

\begin{table}[ht]
\centering
\caption{Average runtime comparison and speedup factors between GeoClaw and STATE.}\label{tab:timing_comparison}
\begin{tabular}{@{}l c@{}}
\toprule
\textbf{Metric} & \textbf{Value} \\
\midrule
Mean GeoClaw wall time (s) & 148.36 \\
Mean GeoClaw CPU time (s)  & 3{,}432.05 \\
Mean STATE time (s) & 0.58 \\
\midrule
Speedup (wall time / STATE) & 256$\times$ \\
Speedup (CPU time / STATE)  & 5{,}930$\times$ \\
\botrule
\end{tabular}
\end{table}

\section{Discussion}
It is valuable to comment on what STATE does \emph{NOT} accomplish.  One of the primary concerns with tsunami early warning systems at present is the prevalence of false alarms \citep{igarashi2011anatomy,kadri2024great}, and the significant economic and public perceptive cost of these false alarms (frequent false alarms may lead to a scenario not unlike the boy who cried wolf).  STATE does not address the potential for a false alarm, but does provide a near immediate estimate of the time frame under which the end user has to complete their evacuation.  STATE also does not eliminate the need for high resolution tsunami modeling, or for existing early warning systems.  Instead, we propose that STATE be used in concert with these technologies to augment and improve existing methods, i.e. STATE can provide the initial, immediate warning whereas more sophisticated systems can provide more detailed information as it becomes available.

STATE is sufficiently efficient that after a tsunami warning is initiated, STATE can be run remotely with end users only required to share their GPS locations from a smart phone, i.e. the end user can receive a personalized evacuation timeline in near real time.  The algorithm itself can be run on a smart phone, but the size of the bathymetry files makes this impractical so we recommend having STATE run on a dedicated server instead with GPS locations being shared remotely.  Coupling a near-instant, and spatially individualized prediction of the tsunami arrival time with existing evacuation apps such as those discussed in \cite{ikeda2016evacuation,rais2022android,traya2022android,han2023development,tada2024development}, will provide a valuable sense of the urgency of the evacuation scenario, i.e. falsely implying an immediate evacuation can lead to unnecessarily negative consequences whereas a semi-accurate prediction of the wave's arrival will provide a more realistic sense of the urgency involved.

\section{Conclusions}
We have presented a simple and extremely computationally efficient algorithm for predicting the arrival time of tsunami waves which is computationally cheap enough to be run on  a smart phone.  STATE is derived from careful modifications to Dijkstra's algorithm using the wave speed of shallow water waves as predicted via freely available bathymetric data.  The utility of this algorithm primarily lies in its computational efficiency and that it can be used to provide targeted information to specific GPS locations shared by end users.

The most immediate extensions of this work are almost entirely from a software engineering perspective.  The most immediate next step is to couple STATE with existing early warning systems, specifically with apps developed for evacuation routes.  Adaptation to incoming and updated data (DART buoys for instance) is immediate but will require interfacing with those technologies and resources.  Another possible extension is to take the 1D path which STATE selects, and simulate the one-dimensional shallow water equations across this path, following the interpolated bathymetry it yields.  Such a calculation would be far more complicated than STATE yet significantly cheaper than solving the full two-dimensional shallow water equations in the full domain.  This simpler 1D version will yield more accurate predictions of wave arrival time, but also provide predictions of the wave height (which STATE does not).

\backmatter

\bmhead{Acknowledgments}
J.P.W. and A.S. would like to thank E. Gunawan, L. Nurromah, and N. R. Hanifa.

\section*{Statements and Declarations}

\bmhead{Funding}
J.P.W. was partially supported by
NSF Grants No. DMS-2206762, DMS-2510495 and No. CCF-2343286 as well as by a Fulbright Scholar award during 2025 while part of this work was completed.

\bmhead{Competing interests}
The authors have no relevant financial or non-financial interests to disclose.

\bmhead{Data availability}
The bathymetry is taken from the GEBCO grid \citep{GEBCO}.  The observed arrival times are taken from \cite{lavigne2007java} for the 2006 Java tsunami and from the NCEI/WDS Global Historical Tsunami Database \citep{NCEI_tsunami_db} for the 2025 Kamchatka tsunami, and the earthquake parameters from \cite{noaa2006java} and \cite{usgs2025kamchatka}.  The output of the GeoClaw simulations and the code that implements STATE are available from the corresponding author on reasonable request.

\bmhead{Author contributions}
H.J.R. conceived the main idea and proposed the algorithm.  A.S. implemented, adjusted, and modified the algorithm, carried out the comparisons with simulations and observations, collected the data, and wrote the initial draft of the manuscript.  J.P.W. provided guidance and direction, acquired the funding, edited the manuscript, and supervised the overall project.  All authors read and approved the final manuscript.

\bibliography{references}

\end{document}